\documentclass[11pt,a4paper]{article}
\usepackage[T1]{fontenc}
\usepackage[utf8]{inputenc}
\usepackage{lmodern}
\usepackage{amsmath,amssymb,amsthm}
\usepackage[margin=2.4cm]{geometry}
\usepackage{setspace}
\usepackage{xcolor}
\usepackage{booktabs,array}
\usepackage{authblk}
\usepackage{cite}
\usepackage{sitender}
\hypersetup{hidelinks,hypertexnames=false}
\numberwithin{equation}{section}

\newcommand{\vev}[1]{\left\langle #1 \right\rangle}
\newcommand{\p}{\partial}
\newcommand{\cA}{\mathcal{A}}
\newcommand{\cW}{\mathcal{W}}
\newcommand{\cN}{\mathcal{N}}
\newcommand{\cO}{\mathcal{O}}
\newcommand{\lb}{\bar\lambda}

\title{\bf Pure spinor tree-level amplitudes without pure spinors}
\author[a,b]{Sitender Pratap Kashyap}
\affil[a]{Institute of Physics of the Czech Academy of Sciences \& CEICO, Na Slovance 2, 182 21, Prague, Czech Republic}
\affil[b]{ICTP - South American Institute for Fundamental Research, IFT-UNESP, Rua Dr.\ Bento Teobaldo Ferraz 271, 01140-070, S\~ao Paulo, SP, Brazil}
\date{E-mail: \texttt{kashyap@fzu.cz}}

\begin{document}
\maketitle
\thispagestyle{empty}

\begin{abstract}
\noindent

We provide a prescription for computing tree-level open superstring amplitudes involving massless states in the pure spinor formalism without making explicit use of pure spinors. A similar prescription was proposed by Berkovits, in turn inspired by earlier work of Lee and Siegel. It was recently shown that this prescription fails to respect the expected $SL(2,\mathbb{R})$ invariance of tree-level amplitudes. In this work, we isolate the reason for this failure and, by examining the role of the fermionic zero modes, arrive at a natural resolution. We provide a path integral justification for our proposal starting from the standard pure spinor amplitude prescription. The new prescription, in particular, bypasses the need to extract the $\lambda^3\theta^5$ component in the computation of amplitudes.
\end{abstract}

\newpage
\setcounter{page}{1}
\tableofcontents
\newpage

\section{Introduction}
\label{sec:intro}

The pure spinor formalism provides a fully super-Poincare covariant route to quantization of super strings \cite{Berkovits:2000fe} . It has produced some impressive results e.g. an all-multiplicity formula for the massless open strings, a three loop computation.  Lee and Seigel in \cite{Lee:2006pa} tried to arrive at simplified superstring amplitudes based on the pure spinor formalism, but, that bypasses the complicated standard zero mode measure 
\begin{equation}
\vev{(\lambda\gamma^m\theta)(\lambda\gamma^n\theta)(\lambda\gamma^p\theta)(\theta\gamma_{mnp}\theta)}=1\, ,
\label{measure}
\end{equation}
and replace it with a much simpler measure. We shall denote this by $\la l^3\t^5\ra$ as a shorthand.  In the above, $\lambda^\alpha$ is the pure spinor satisfying $\lambda\gamma_{m}\lambda=0\; \forall \;m $ with $\gamma^m_{\alpha\beta}$ being the gamma matrices in 10 spacetime dimensions. 
The main idea is to arrive at a working rule that somehow assumes that all the pure spinors have been integrated out. In fact, Berkovits in \cite{Berkovits:2016xnb} proposed such a prescription

\begin{equation}
\cA_N\propto\int\prod_{i=4}^{N}dz_i\; z_{12}z_{23}z_{31}\,\vev{U_1(z_1)U_2(z_2)\cdots U_N(z_N)}\, ,\qquad \vev{1}=1\, .
\label{oldrule}
\end{equation}
where, $U_i$ are the integrated vertex operators that are depend on $\lambda$ through the ghost Lorentz current $N^{mn}$. Notice that for $i=1,2,3$ still have the integrated vertex operators unlike the standard prescription for which the first three are the unintegrated vertex operators $V_i$. To use this, we simply perform all the Wick contractions and sets $\theta^\alpha=0$ at the end. For external gluons this gives the correct answer. For one gluon and two gluinos, however, it was found in \cite{Azevedo:2025ank} that the three-point correlator contains additional terms that break the $SL(2,\mathbb R)$ invariance as well as the gauge invariance.

In the bosonic string, the two kinds of vertex operators differ only by a factor of the $c$ ghost, and one is free to describe all the external states by the same matter operator, with the ghosts contributing only the factor $z_{12}z_{23}z_{31}$. It is natural to ask whether something similar is possible here, where $V$ and $U$ are very different objects. Such a prescription would be particularly welcome for the amplitudes with massive states \cite{Berkovits:2002qx,Chakrabarti:2018mqd,Chakrabarti:2018bah}, for which the use of \eqref{measure} requires the expansion of complicated superfields to several orders in $\theta^\alpha$.

In this work, we explain the failure of \eqref{oldrule} and show how to repair it, for an arbitrary number of massless states. Our proposal is to replace this with \begin{equation}
\cA_N=\f{1}{2880}\int\prod_{i=3}^{N-1}dz_i\;z_{12}\,z_{2N}\,z_{1N}\;\vev{\cW_1(z_1)\,U_2(z_2)\,U_3(z_3)\cdots U_N(z_N)}
\label{newrule}
\end{equation}
where, 
\begin{equation}
\cW=\theta^{16}\left(a_m\p X^m+2\,\zeta_\alpha\p\theta^\alpha\right)e^{ik\cdot X}\, ,\qquad \chi^\alpha=ik_m(\gamma^m\zeta)^\alpha
\label{Wop}
\end{equation}
where $a_m$ and $\chi^\alpha$ are the polarizations of the gluon and the gluino on leg 1, and
\begin{equation}
\theta^{16}\equiv\frac{1}{16!}\,\epsilon_{\alpha_1\cdots\alpha_{16}}\theta^{\alpha_1}\cdots\theta^{\alpha_{16}}\, .
\label{theta16}
\end{equation}
and $\epsilon_{\alpha_1\cdots\alpha_{16}}$ is the usual Levi-Civita symbol. 
The expectation value is defined by free field contractions of $X^m$, $p_\alpha$ and $\theta^\alpha$, with the zero modes of $\theta^\alpha$ saturated by $\vev{\theta^{16}}=1$. The pure spinors enter only through the Lorentz current $N^{mn}$ inside the operators $U$. In the ghost sector we set $\vev1=1$, and the correlators of $N^{mn}$ are determined by its current algebra of level $-3$.

We arrive at \eqref{newrule} in two ways, an intuitive method and a more formal rigorous reduction of the standard prescription.  

The rest of the paper is organised as follows: In section \ref{sec:review} we recall the the pure spinor formalsim that we shall use, in section \ref{sec:intuitive} we provide the intuitive argument that leads to our prescription, in section \ref{sec:origin} we provide the path integral reduction of the standard prescription to our prescription and finally we end with \ref{sec:discussion}. 

In this version we provide the essential idea and the results, and will present the more comprehensive arguments and derivations in the subsequent version of this manuscript. 
\section{Pure spinor review}
\label{sec:review}

The holomorphic sector of the pure spinor formalism in a flat background is described by the free worldsheet action \cite{Berkovits:2000fe}
\begin{equation}
S=\frac{1}{2\pi}\int d^2z\left(\tfrac12\,\p X^m\bar\p X_m+p_\alpha\bar\p\theta^\alpha-w_\alpha\bar\p\lambda^\alpha\right) ,
\label{action}
\end{equation}
where $(X^m,\theta^\alpha)$, with $m=0,\dots,9$ and $\alpha=1,\dots,16$, are the coordinates of the ten-dimensional $\mathcal N=1$ superspace, $p_\alpha$ is the conjugate momentum of $\theta^\alpha$, and $\lambda^\alpha$ is a commuting spinor satisfying the pure spinor constraint $\lambda\gamma^m\lambda=0$. The physical states lie in the cohomology of the BRST charge
\begin{equation}
Q=\oint dz\,\lambda^\alpha d_\alpha\, ,
\label{Q}
\end{equation}
where $d_\alpha=p_\alpha -\f{1}{2}(\g_m\t)_\a\p X^m-\f{1}{8}(\g_m\t)_\a(\t\g^m\p\t)$. The integrated vertex operator U and unintegrated vertex operator V satisfy \begin{equation}
QV=0\, ,\qquad QU=\p V\, .
\label{BRST}
\end{equation}
The massless open string states are described by the superfields $A_\alpha$, $A_m$, $W^\alpha$ and $F_{mn}=\p_mA_n-\p_nA_m$ of the linearized ten-dimensional super Yang--Mills theory, in terms of which the vertex operators are
\begin{equation}
V=\lambda^\alpha A_\alpha\, ,\qquad
U=\p\theta^\alpha A_\alpha+\Pi^mA_m+d_\alpha W^\alpha+\tfrac12N^{mn}F_{mn}\, ,
\label{VU}
\end{equation}
where $N^{mn}=\f{1}{2}\rb{w\g^{mn}\l}$ is the Lorentz current of the ghosts, and generate a current algebra at level $-3$. $\Pi^m=\p X^m +\f{1}{2}\rb{\t\g^m\p\t}$ is supersymmetric momentum. Also, the matter Lorentz current $-\f{1}{2}\rb{p\g^{mn}\t}$ generates a level four current algebra. Further, the massless superfields satisfy the following equations of motion
\begin{align}
D_\alpha A_\beta+D_\beta A_\alpha&=\gamma^m_{\alpha\beta}A_m\, , &
D_\alpha A_m&=(\gamma_mW)_\alpha+\p_mA_\alpha\, ,\nonumber\\
D_\alpha W^\beta&=\tfrac14(\gamma^{mn})_\alpha{}^\beta F_{mn}\, , &
D_\alpha F_{mn}&=\p_m(\gamma_nW)_\alpha-\p_n(\gamma_mW)_\alpha\, .
\label{SYM}
\end{align}

In the gauge $\theta^\alpha A_\alpha=0$ \cite{Harnad:1985bc,Policastro:2006vt}, the superfields are \begin{align}
A_\alpha&=\Big[\tfrac12(\gamma^m\theta)_\alpha a_m+\tfrac13(\gamma_m\theta)_\alpha(\theta\gamma^m\chi)-\tfrac1{32}(\gamma_m\theta)_\alpha(\theta\gamma^{mnp}\theta)f_{np}+\cdots\Big]e^{ik\cdot X}\, ,\nonumber\\
A_m&=\Big[a_m+(\theta\gamma_m\chi)-\tfrac18(\theta\gamma_{mnp}\theta)f^{np}+\cdots\Big]e^{ik\cdot X}\, ,\nonumber\\
W^\alpha&=\Big[\chi^\alpha-\tfrac14(\hat f\theta)^\alpha-\tfrac i4(\gamma^{mn}\theta)^\alpha k_m(\theta\gamma_n\chi)+\cdots\Big]e^{ik\cdot X}\, ,\nonumber\\
F_{mn}&=\Big[f_{mn}+ik_m(\theta\gamma_n\chi)-ik_n(\theta\gamma_m\chi)+\cdots\Big]e^{ik\cdot X}\, .
\label{thetaexp}
\end{align}
where, $a_m$ and $\chi$ are the gluon and gluino polarizations respectively and satisfy $a_m k^m=({\g^m\chi})_\a k_m=0$.
The colour-ordered tree-level amplitude for $N\ge 3$ is given by\cite{Berkovits:2000fe}
\begin{equation}
\cA_N^{\rm std}=\int\prod_{i=3}^{N-1}dz_i\,\vev{V_1(z_1)\,V_2(z_2)\,U_3(z_3)\cdots U_{N-1}(z_{N-1})\,V_N(z_N)}\, ,
\label{stdrule}
\end{equation}
normalized with \eqref{measure}. We have chosen to fix the positions of the legs 1, 2 and $N$. For the colour ordering $(1,2,\dots,N)$ the integration region is $z_1>z_2>z_3>\cdots>z_N$, up to cyclic rotations. The same region is used in \eqref{newrule}. 
For three gluons, or one gluon and two gluinos, we shall denote the super Yang--Mills three-point amplitude by
\begin{equation}
A_3=X_0+X_1-X_2+X_3\, ,
\label{A3}
\end{equation}
with
\begin{align}
X_0&=-i\left[(k_3\cdot a_1)(a_2\cdot a_3)+(k_1\cdot a_2)(a_1\cdot a_3)+(k_2\cdot a_3)(a_1\cdot a_2)\right] ,\nonumber\\
X_1&=a^1_m(\chi_2\gamma^m\chi_3)\, ,\qquad X_2=a^2_m(\chi_1\gamma^m\chi_3)\, ,\qquad X_3=a^3_m(\chi_1\gamma^m\chi_2)\, .
\label{YX}
\end{align}
The polarizations $\chi_i$ are anticommuting, so that $\chi_i\gamma^m\chi_j=-\chi_j\gamma^m\chi_i$.

\section{The intuitive argument}
\label{sec:intuitive}
Let us go back to the heart of failure of the old prescription in dealing with the fermions and consider correlator with leg 1 be a gluon and legs 2 and 3 be gluinos along with an additional $\t^{16}$ at $z_0$
\begin{equation}
\Big\la\theta^{16}(z_0)\,U_1(z_1)\,U_2(z_2)\,U_3(z_3)\Big\ra_0=\frac{a_{1m}(\chi_2\gamma^m\chi_3)}{z_{12}\,z_{23}\,z_{13}}\left[1+\frac{z_{23}^2}{2\,z_{12}\,z_{13}}\;\frac{z_{10}^2}{z_{20}\,z_{30}}\right].
\label{cross}
\end{equation}
We note that the first term is the expected answer of a gluon and two gluino amplitude, and the second one is the unwanted term, which of course is expected as there are four marked points. But, this structure  provides the insight on where the problem lies.  Let us look at two limits. For $z_0\to\infty$, we obtain
\begin{equation}
\lim_{z_0\to\infty}\Big\la\theta^{16}(z_0)\,U_1U_2U_3\Big\ra_0=\frac{a_{1m}(\chi_2\gamma^m\chi_3)}{z_{12}\,z_{23}\,z_{13}}\cdot\frac12\left(\frac{z_{13}}{z_{12}}+\frac{z_{12}}{z_{13}}\right).
\label{failure}
\end{equation}
This is precisely the discrepancy found in \cite{Azevedo:2025ank}. For $z_0\to z_1$, on the other hand, the unwanted term vanishes,
\begin{equation}
\lim_{z_0\to z_1}\Big\la \theta^{16}(z_0)\,U_1U_2U_3\Big\ra_0=\frac{a_{1m}(\chi_2\gamma^m\chi_3)}{z_{12}\,z_{23}\,z_{13}}\,,
\label{cure}
\end{equation}
and we are left with the correct answer. Hence, what is wrong with \eqref{oldrule} is not the use of the operators $U$, but the extra point.

\subsection{Placing \texorpdfstring{$\theta^{16}$}{theta16} on an external leg}
\label{sec:place}

The limit \eqref{cure} suggests that, we modify one of the external legs and demand that this be a primary of weight one. For a gluon, the limit $z_0\to z_1$ of $\theta^{16}(z_0)U_1(z_1)$ gives $\theta^{16}a_m\p X^me^{ik\cdot X}$, together with terms proportional to $f_{mn}$. These terms are separately primary, but, they do not contribute to the three-point functions, and hence we drop them. For a gluino such a limit is singular due to the $p_\a$ and $\t^\b$ OPE. However, the gluino on special leg needs to be paired with a $p_\alpha\chi^\alpha$ on another leg. The simplest choice for this is $\p\theta^\alpha$, which leads to
\begin{equation}
\cW=\theta^{16}\left(a_m\p X^m+c\,\zeta_\alpha\p\theta^\alpha\right)e^{ik\cdot X}\,.
\label{ansatz}
\end{equation}
 with an arbitrary spinor $\z$ and a constant $c$ to be determined. $\z$ is related to $\chi$ as $\chi^\alpha=ik_m(\gamma^m\zeta)^\alpha$. Further, $\zeta_\alpha$ is defined up to $\zeta\to\zeta+\slashed{k}\kappa$ with an arbitrary spinor $\kappa^\alpha$, due to  $\slashed{k}\chi=0$ and $k^2=0$. 

To fix the constant $c$, let leg 1 be a gluino, leg 2 a gluon and leg 3 a gluino, so that 
\begin{equation}
z_{12}z_{23}z_{13}\,\Big\la\cW_1U_2U_3\Big\ra=ic\,(a_2\cdot k_3)(\zeta_1\chi_3)+\tfrac{ic}2\,\zeta_1\slashed{k}_2\slashed a_2\chi_3=-\tfrac c2\,a_{2m}(\chi_1\gamma^m\chi_3)\,,
\label{fgf}
\end{equation}
where we have used momentum conservation and the Dirac equation. Notice that the spinor $\zeta_1$ has combined into the physical polarization $\chi_1$, and the dependence on the positions has disappeared. With the special leg on the gluon instead, \eqref{cure} with the legs 1 and 2 interchanged gives $-a_{2m}(\chi_1\gamma^m\chi_3)$. Independence of the amplitude on choice of which leg to make special leads to \begin{equation}
c=2\,.
\end{equation}
For three gluons we find $-i\left[(a_1\!\cdot k_3)(a_2\!\cdot a_3)+{\rm cyclic}\right]$, which is the correct answer.

Thus, we have arrived at the operator \eqref{Wop}. The integrated vertex operators can be added without introducing any new marked point, leading to \eqref{newrule}, up to the overall constant. This as it stands is a guess for $N>3$, motivated by the symmetry and the three-point functions. Now we provide a more formal derivation based on a path integral reduction of standard amplitude prescription.  

\section{Sketch of path integral derivation }
\label{sec:origin}
In this section we sketch the basic arguments that show that the amplitude prescription follows from the standard prescription by an appropriate set of manipulations. Let us begin by setting $z_1=\infty$, $z_2=1$, $z_N=0$, and let us define $k_P=k_2+\cdots+k_N=-k_1$. We take $k_P$ slightly off the mass shell, while keeping the legs $2,\dots,N$ on shell. Let us denote $\varepsilon=\frac12k_P^2$. The legs $2,\dots,N$ create a state at the origin. With these, let us consider the following ghost number 2, 1 and 0 states 
\begin{align}
|\Xi \rangle&=\mathcal P_0\;V_2(1)\int\prod_{i=3}^{N-1}dz_i\,U_i(z_i)\;V_N(0)|0\rangle\, , \\
|\Phi\rangle&=\mathcal P_0\;U_2(1)\int\prod_{i=3}^{N-1}dz_i\,U_i(z_i)\;V_N(0)|0\rangle\, ,\\
|\Psi\rangle&=\mathcal P_1\,U_2(1)\int\prod_{i=3}^{N-1}dz_i\,U_i(z_i)\;U_N(0)|0\rangle\, 
\label{states}
\end{align}
where, $\mathcal{P}_l$ projects to the oscillator level $l$. We shall represent the corresponding operators with same letters. The standard prescription is written in terms of the ghost number 2 state $|\Xi\ra$, while the new prescription involves the ghost number zero state $|\Psi\ra$. The ghost number 1 state $|\Phi\ra$ allows us to transition from the old prescription to the new prescription. It can be shown that the operators corresponding to these states satisfy the following equations 
\begin{equation}
Q\Phi=\varepsilon\,\Xi\,,\qquad Q\Psi=\p\Phi+O(\varepsilon) \label{descent}
\end{equation}

We can further show after a long and involved argument that the above equations lead to the following form of the operators 
\begin{equation}
\Phi=V[a_P,\chi_P]+Q\Lambda\,,\quad 
\Psi=U[a_P,\chi_P]+\p\Lambda , \quad k_P\cdot a_P=\slashed{k}_P\chi_P=0\,.
\end{equation}
where, $a_P$ and $\chi_P$ are the multi-particle effective polarizations, in terms of the single particle polarizations. The operators V and U, have a form similar to that given in  \eqref{VU}, but with the multiparticle data $a_P$ and $\chi_P$. 

We can see show that the standard prescription, that involves $\Xi$, can now be written in terms of the $\Phi$ as follows  
\begin{equation}
\cA_N=\lim_{\varepsilon\to0}\frac1\varepsilon\la V_1\,Q\Phi\ra_{PS}=\lim_{\varepsilon\to0}\frac1\varepsilon\la(QV_1)\,\Phi\ra_{PS} =\la\widetilde V_1\,V[a_P,\chi_P]\ra_{PS}\,,\qquad \widetilde V_1\equiv\lim_{\varepsilon\to0}\frac{QV_1}\varepsilon\,.
\label{transfer}
\end{equation}
A simple computation shows that 
\begin{equation}
2880\cA_N=-\,a_1\cdot a_P-2\,\zeta_1\chi_P
\label{stdpair}
\end{equation}

\subsection{An equivalent path integral with all the zero modes on one leg}\label{sec:equiv}
In the non-minimal formalism\cite{Berkovits:2005bt}  following the quartet argument one adds a bosonic pure spinor $\lb_\alpha$ and a fermionic spinor $r_\alpha$, with $\lb\gamma^m\lb=\lb\gamma^mr=0$ . This allows us to regularize the integral over the non-compact space of the pure spinors without modifying the cohomology. The zero mode prescription \eqref{measure} can then be written as an ordinary integral,
\begin{equation}
\la\mathcal{F}\ra_{PS}=\frac1{\mathcal{K}}\int[d\lambda][d\bar\lambda\,d r]\,d^{16}\theta\;\mathcal{N}\,\mathcal F(\lambda,\theta)\,,\qquad \cN=e^{-\{Q,\lb_\alpha\theta^\alpha\}}=e^{-\lambda\lb-r\theta}\,,
\label{nm}
\end{equation}
for any function $\mathcal F$ of the zero modes, where $\lambda\lb=\lambda^\alpha\lb_\alpha$, $r\theta=r_\alpha\theta^\alpha$, the brackets denote the Lorentz invariant measures of \cite{Berkovits:2005bt}, and the constant $\mc{K}$ is fixed by $\la \l^3\t^5\ra_{PS}=1$.

Let us now a \emph{different} path integral, in which the complete zero mode factor $\cN\,\la \l^3\t^5\ra$ is inserted on leg 1. All the other legs are described by integrated vertex operators. On leg 1 we also need an operator of weight one, for which we take
\begin{equation}
\cO_1=\left(b_m\p X^m+\xi_\alpha\p\theta^\alpha\right)e^{ik_1\cdot X}\,,\qquad b\cdot k_1=0\,,
\end{equation}
with $b_m$ and $\xi_\alpha$ to be determined. 

Let $\mathcal I[\cdots]$ denote the path integral with the insertions $[\cdots]$ over all the fields, including $\lb_\alpha$ and $r_\alpha$. We fix the positions as before. Notice that $\cN \la \l^3\t^5\ra\cO_1$ has weight one, its overlap with a state of level $\ell$ at the origin behaves as $z_1^{-1-\ell}$. Let us mulitply this with $z_{12}z_{2N}z_{1N}\to z_1^2$. Due to this only $\ell\leq1$ can contribute. At level zero there is no oscillator that could be contracted with $\p X^m$ or $\p\theta^\alpha$, except for the plane wave, which gives $b\cdot k_P=0$. Now, we are left with $\Psi$. The factor $\cN \la \l^3 \t^5\ra$ saturates the zero modes. After a little algebra,  we obtain
\begin{equation}
\frac1{\mathcal{K}}\lim_{z_1\to\infty}z_1^2\;\mathcal I\big[(\cN\,\l^3\t^5\,\cO_1)(z_1)\,\Psi(0)\big]=-\,b\cdot a_P-\xi\chi_P\,.
\label{newpair}
\end{equation}
This is equal to \eqref{stdpair} for
\begin{equation}
b_m=a_{1m}\,,\qquad \xi_\alpha=2\,\zeta_{1\alpha}\,.
\label{match}
\end{equation}
The factor of $2$ agrees with the one found from the three-point function in section \ref{sec:intuitive}, by an independent calculation. All the operators in the new path integral are primary operators located at the external legs. After restoring the positions, we conclude 
\begin{equation}
\mathcal{A}_N=\frac1{2880\,\mathcal{K}}\int\prod_{i=3}^{N-1} d z_i\;z_{12}\,z_{2N}\,z_{1N}\;\mathcal I\big[(\mathcal{N}\,\la \l^3\t^5\ra\,\cO_1)(z_1)\,U_2(z_2)\cdots U_N(z_N)\big]\,.
\label{equal}
\end{equation}

\subsection{The origin of \texorpdfstring{$\theta^{16}$}{theta16}}\label{sec:theta}
Finally we are now ready to demonstrate how the $\t^{16}$ appears in our amplitude prescription.  The space of pure spinors has eleven dimensions, and so $r_\alpha$ has eleven independent components. The integral over them selects the term with eleven $r$'s in $\cN$, which comes with eleven $\theta$'s \cite{Berkovits:2005bt}. The factor $\l^3\t^5$ contains five more. The product of sixteen $\theta$'s is unique, and its coefficient follows from \eqref{nm} with $\la \l^3\t^5\ra_{PS}=1$. finally, on integrating all other variables other than $\t$, we arrive at 
\begin{equation}
\int[d\lambda][d\bar\lambda \,d r]\;\mathcal{N}\;(\l^3\t^5)=\mathcal{K}\,\theta^{16}
\label{origin}
\end{equation}
Finally we can see the origin of $\theta^{16}$:  eleven of them come from the regulator $\cN$, and five from the factor $\l^3 \t^5$. Since both these are located at $z_1$, so is $\theta^{16}$.

\section{Discussion}
\label{sec:discussion}

We have shown that the tree-level amplitudes of massless open superstring states can be computed in the pure spinor formalism without unintegrated vertex operators. This amounts to placing the sixteen zero modes of $\theta^\alpha$ on one of the external legs. We arrived at this result in two ways. In the first more intuitive one, we traced the failure of the earlier proposals \cite{Lee:2006pa,Berkovits:2016xnb}, found in \cite{Azevedo:2025ank}, to an additional marked point on the worldsheet. We correct this failure by removing this marked point using $SL(2,\mathbb R)$ invariance of the three-point functions. In the second one, we started from the functional integral of the standard prescription and integrated out all the fields other than $\t$. This explains where the sixteen $\theta$'s come from, and it proves that the prescription is equivalent to the standard one for an arbitrary number of gluons and gluinos.

There are two limitations that should be kept in mind. The supersymmetry of the prescription is not manifest, since one of the legs is described by polarizations rather than by superfields. Moreover, we have not claimed that \eqref{newrule} makes the computation of the known amplitudes shorter. Its value is conceptual, in that it shows that a correct prescription without unintegrated vertex operators exists, and gives one form that it can take. In fact we have been made aware of another derivation  by Thiago et. al of amplitude prescription in the B-RNS-GSS prescription \cite{Thiago}

Our original motivation is the computation of amplitudes with massive external states. The derivation given here is for massless states only, and the massive case requires a separate analysis. For the legs $2,\dots,N$ we have used only a few properties of the vertex operators, namely \eqref{BRST}, their conformal weights, and the fact that the ghosts enter $U$ only through $N^{mn}$. The integrated vertex operator of the first massive states has a similar structure \cite{Chakrabarti:2018mqd}, and it would be interesting to see whether the derivation can be extended to the case in which leg 1 is massless and some of the other legs are massive. When leg 1 is itself massive, the fused state is at a higher level and the operator \eqref{Wop} has to be replaced by a new one. We hope to return to these questions in the future.

\section*{Acknowledgments}
I am grateful to for Renann Lipinski Jusinskas for discussion on related topics and Mritunjay Verma for his comments on the draft. I am supported by the Marie Skl{}odowska-Curie Actions -- COFUND project, which is co-funded by the European Union (Physics for Future -- Grant Agreement No.\ 101081515). I also thank ICTP-SAIFR (FAPESP grant 2021/14335-0), where I had been thinking about these problems. I acknowledge the use of the AI models Claude, developed by Anthropic, and ChatGPT,
developed by OpenAI at various stages of this work and in the editing this manuscript.  I take full responsibility for the content of this paper, including any remaining
errors.

\end{document}